\documentclass[%12pt,  
twocolumn, prl
]{revtex4-2}
\usepackage{amsmath}
\usepackage[draft]{graphicx}
\usepackage{xcolor}
\usepackage[colorlinks]{hyperref}
\usepackage{siunitx} % allows $_\text{}$
\usepackage[normalem]{ulem}

\newcommand{\pdag}{{\phantom{\dag}}}
\newcommand{\beq}{\begin{equation}}
\newcommand{\eeq}{\end{equation}}
\newcommand{\q}{{\bf q}}
\renewcommand{\k}{{\bf k}}
\newcommand{\p}{{\bf p}}

\begin{document}

\title{Two-dimensional coherent spectroscopy of semiconductor Rydberg excitons}
	
	\date{\today}
		\author{M.~Harati}
	\affiliation{Experimentelle Physik 2, Technische Universit\"at Dortmund, 44221 Dortmund, Germany}
    		\author{L.~Fiene}
	\affiliation{Experimentelle Physik 2, Technische Universit\"at Dortmund, 44221 Dortmund, Germany}
	\author{M.~Aßmann}
	\affiliation{Experimentelle Physik 2, Technische Universit\"at Dortmund, 44221 Dortmund, Germany}
		\author{J.~Heck\"otter}
	\affiliation{Experimentelle Physik 2, Technische Universit\"at Dortmund, 44221 Dortmund, Germany}

    \author{Ned Wheaton}
    \affiliation{School of Physics and Astronomy, Monash University, Victoria 3800, Australia}
        \author{Meera M.~Parish}
\affiliation{School of Physics and Astronomy, Monash University, Victoria 3800, Australia}
\author{Jesper Levinsen}
\affiliation{School of Physics and Astronomy, Monash University, Victoria 3800, Australia}

	\begin{abstract}
		The strong mutual interactions between Rydberg excitons in semiconductors can give rise to pronounced coherent many-body phenomena. 
Here, we investigate coherent couplings between $P$-envelope Rydberg excitons in Cu$_2$O using two-dimensional coherent spectroscopy. The experimental spectra reveal pronounced off-diagonal peaks between $P$ exciton states of adjacent principal quantum numbers. Our theoretical model accounting solely for coherent exciton-exciton interactions reproduces the main spectral features, while deviations point toward additional inelastic scattering processes.  
We determine the homogeneous linewidths and corresponding optical coherence times and quantify the inhomogeneous broadening. 
Our results demonstrate that multidimensional coherent spectroscopy provides access to coherent many-body physics in semiconductor Rydberg systems with a rich excitonic level structure.        
	\end{abstract}
	\maketitle

Coherent control of quantum states is a fundamental requirement for potential applications in quantum information processing~\cite{ramsay_review_2010, fras_multi-wave_2016}. 
This control has been demonstrated optically for excitons (bound states of electrons and holes in a semiconductor) in a variety of systems, such as quantum dots~\cite{suzuki_coherent_2016} and quantum wells \cite{patton_coherent_2005}.
Beyond the coherent control of individual states, exciton-exciton interactions are of particular interest, since they are the basis for collective phenomena and many-body correlations. 
Therefore,  interaction-induced coherent  couplings between different excitonic states have been extensively investigated in 
    quantum dots~\cite{mermillod_dynamics_2016} and quantum wells~\cite{moody_coherent_2014}, 
	as well as in atomically thin semiconductors~\cite{hao_coherent_2016}.

Rydberg states of excitons with large principal quantum numbers $n$ present a unique exciton system with fascinating properties that are fundamentally different compared to ground-state excitons. 
In the semiconductor Cu$_2$O, Rydberg excitons up to  $n=30$ have been observed with  wavefunctions that reach the $\mu$m scale~\cite{kazimierczukGiantRydbergExcitons2014c, versteeghGiantRydbergExcitons2021}. 
Similarly to their atomic counterparts~\cite{gallagherRydbergAtoms1994}, Rydberg excitons exhibit a  polarizability ($\sim n^7$) that makes them highly sensitive to  
external static~\cite{heckotterScalingLawsRydberg2017a} and microwave 
fields~\cite{gallagher_microwave-optical_2022,pritchettGiantMicrowaveOptical2024}.
In addition, strong  interactions with tiny densities of free~\cite{semkatInfluenceElectronholePlasma2019,heckotterRydbergExcitonsPresence2018,stolzScrutinizingDebyePlasma2022} and static~\cite{krugerInteractionChargedImpurities2020, bergenLargeScalePurification2023}  charges were observed that render Rydberg excitons potentially useful for sensing applications~\cite{assmannSemiconductorRydbergPhysics2020,heckotter_rydberg_2024}. 
Their large  dipole moments ($\sim  n^2$) give rise to strong and 
	long-ranged van der Waals interactions between Rydberg excitons~\cite{waltherInteractionsRydbergExcitons2018a, heckotterAsymmetricRydbergBlockade2021, morawetz_many-particle_2023}. 
	The resulting strong optical nonlinearities~\cite{waltherGiantOpticalNonlinearities2018a, 
	zielinska-raczynskaNonlinearOpticalProperties2019, 
	morinSelfKerrEffectYellow2022} can be further enhanced using optical cavities %, especially, when 
    where Rydberg-exciton polaritons are formed~\cite{orfanakisRydbergExcitonPolaritons2022, makhoninNonlinearRydbergExcitonpolaritons2024}. 
%Applications that utilize these interactions have been proposed for simulations of quantum many-body systems~\cite{taylorSimulationManybodyDynamics2022}.
    
	Exploiting many-body interactions and coherent control of the Rydberg exciton system requires experimental access to their coherence properties and couplings. 
    While recent experiments investigated quantum coherences between $S$ and $D$ exciton states~\cite{chakrabarti_direct_2025, farenbruch_coherence_2025} and coherence times of $P$ excitons~\cite{zhou_emission_2025}, 
coherent couplings of $P$ excitons have so far only been considered in time-integrated spectra~\cite{grunwaldSignaturesQuantumCoherences2016}. Coherent couplings between different $P$-exciton states under pulsed excitation remain unexplored so far.

In this work, we report the experimental observation of coherent couplings between odd parity $P$ exciton states  via optical two-dimensional coherent spectroscopy (2DCS). 
Off-diagonal peaks emerge in the 2DCS maps, providing signatures of  coherent couplings between $P$ exciton states of multiplets with principal quantum numbers from $n=4$ to $n=7$. 
We present a theoretical model incorporating coherent exciton-exciton interactions that reproduces the main spectral features  of the experimental 2DCS spectra across all principal quantum numbers.
In addition to investigating coherent couplings, a characterization of linewidths of individual exciton states is important for understanding dephasing processes. 
The 2DCS spectra enable us to determine homogeneous linewidths and demonstrate that inhomogeneous broadening is low, even in a sample of 8 $\mu$m thickness.

\begin{figure}[ht]
		\centering
		\includegraphics[draft=false,width=\linewidth]{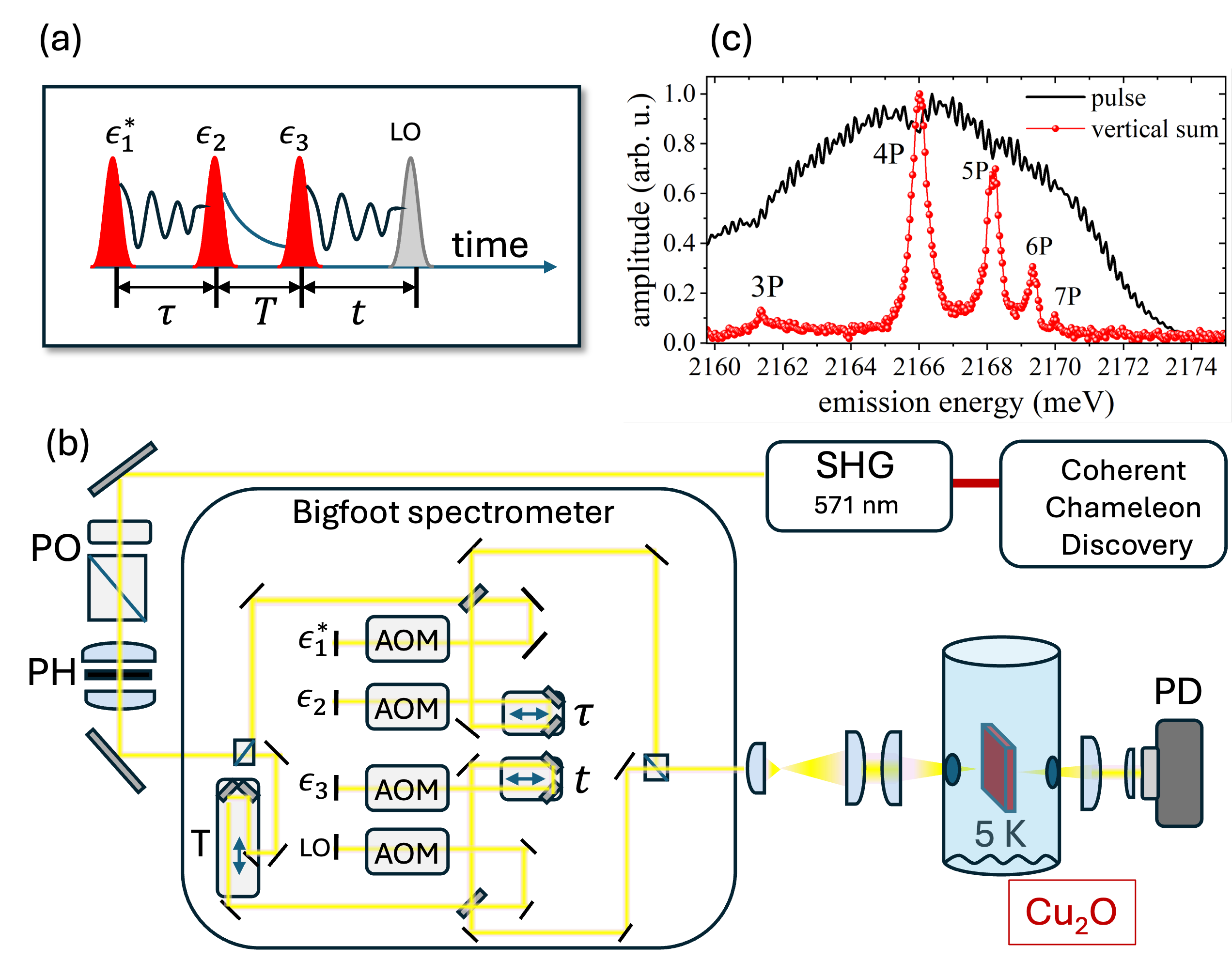}
		\caption{(a)  Rephasing pulse 
		sequence. The first pulse $\epsilon_1^*$ is conjugate to the second 
		pulse $\epsilon_2$ and third pulse $\epsilon_3$. The fourth pulse 
		serves as a local oscillator for heterodyne detection of the FWM 
		signal. (b) Scheme of the experimental setup. PO: polarizing optics. PH: pinhole. PD: photodiode. The laser beam is split into four beams, each individually delayed by a delay line and modulated by an AOM. 
	(c) Laser intensity spectrum (black) covering resonance energies of exciton states from $n=3$ 
	to $n=7$. The red line represents an 
	emission spectrum of the actual sample, resulting from vertical integration of the 2D map 
	in Fig.~\ref{fig:2}.
} 
		\label{fig:1}
	\end{figure}

\paragraph{Experiment.---}
		2DCS is an enhanced four-wave mixing (FWM) technique that provides both high spectral and high temporal resolution simultaneously~\cite{smallwood_multidimensional_2018, mukamel_multidimensional_2000}. 
	Three subsequent laser pulses 
	interact with the sample to induce a third-order nonlinear optical response. 
	We focus on the so-called one-quantum rephasing pulse sequence, 
	where the first pulse with amplitude 
	$\epsilon_1^*$ is conjugate to the latter two with amplitudes $\epsilon_2$ 
	and $\epsilon_3$, as schematically depicted in Fig.~\ref{fig:1}(a). 
	The first pulse excites a coherence in the system that evolves during time $\tau$. The second pulse {converts the coherence into a} population {that evolves during time $T$}. The third pulse again creates a coherence  that is emitted as the FWM signal. A fourth pulse (local oscillator: LO) is used for heterodyne detection of the FWM signal after time $t$. 
	Subsequent Fourier-transformation with respect to the inter-pulse time delays $\tau$ and $t$ unfolds the FWM signal onto a two-dimensional map which directly correlates the absorption with the emission axes  at a specific waiting time $T$ between the second and third 
	excitation pulse~\cite{mukamel_multidimensional_2000,li_optical_2023,cho_coherent_2008}. 
	The spectral resolution $\Delta E$ is given by the scan range of the $\tau$ and $t$ delays. We chose {a range of 50~ps}  each, resulting in $\Delta E \sim 82~\mu$eV along each axis.

	We employ a multidimensional optical nonlinear spectrometer (Bigfoot by MONSTR 
	Sense Technologies) and measure the FWM signal in a collinear geometry, see Fig.~\ref{fig:1}(b). 
	To isolate a specific nonlinear response, each pulse is frequency-tagged 
	with an individual frequency $\Omega_i$ ($i=1,2,3,4$)  by acousto-optic 
	modulators (AOM) and the signal emitted by the sample is then detected by a lock-in amplifier 
	locked to the corresponding frequency $\Omega_\text{sig}$~\cite{nardin_multidimensional_2013}. For rephasing signals, 
	$\Omega_\text{sig}=-\Omega_1+\Omega_2+\Omega_3$. 
	The time delays $\tau$, 
	$T$ and $t$ are controlled via three individual delay lines and 
	phase-stabilization is achieved by sending a 1064~nm continuous wave 
	reference laser along all four optical paths and using its beating signal 
	as the reference for lock-in detection~\cite{nardin_multidimensional_2013}. 

    The laser beam containing all four pulses is enlarged by a telescope and focused by a lens with 100~mm focal length onto the sample. The effective beam diameter at the sample is 13~$\mu$m ($1/e^2$). The total average optical power is 2.5 mW, corresponding to an excitation density of $10^{15}~$cm$^{-3}$, see \cite{som}.

\begin{figure}[ht]
	\centering
	\includegraphics[draft=false,width=\linewidth]{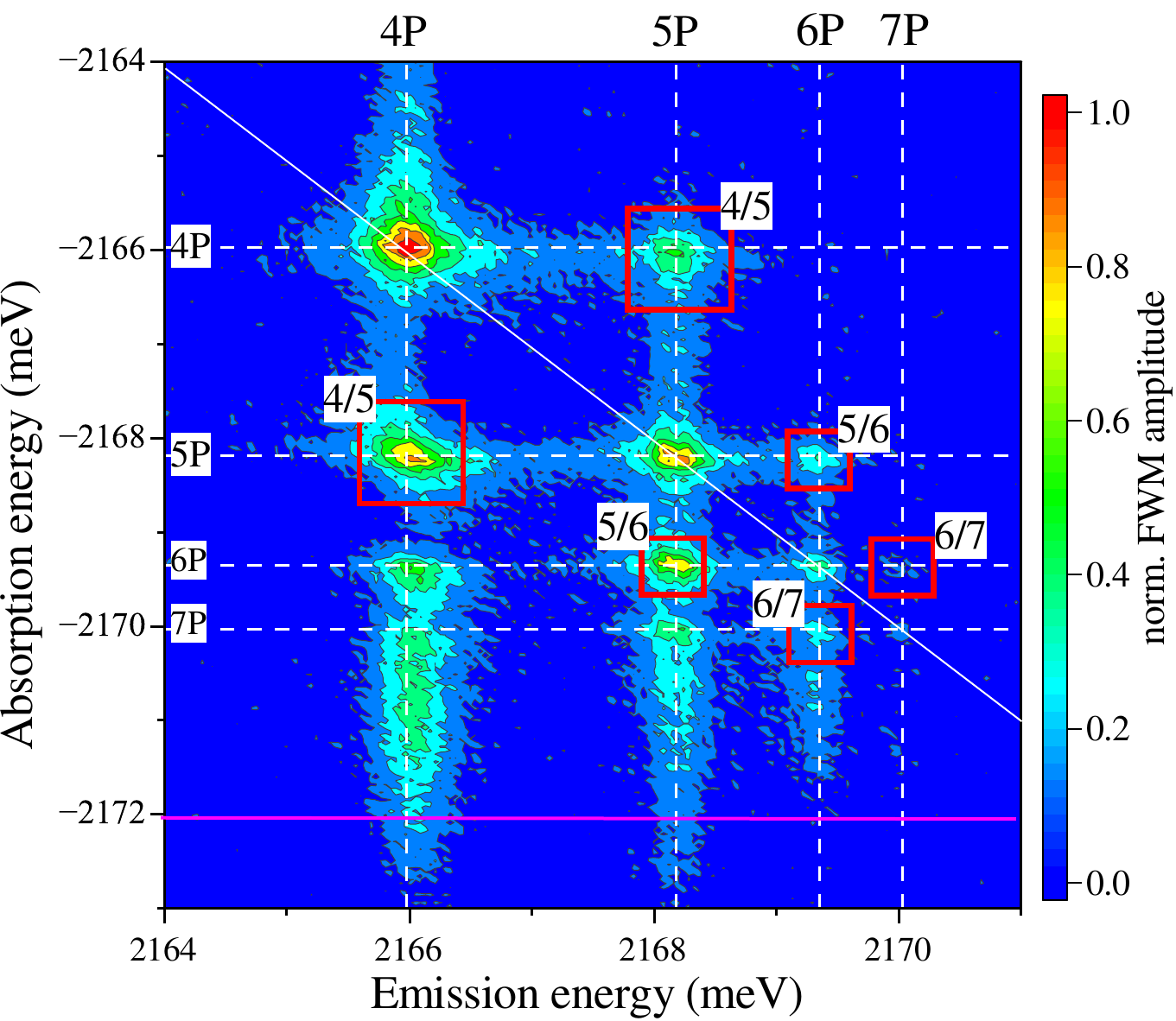}	
	\caption{Two-dimensional amplitude spectrum in rephasing configuration of exciton states $n=4$ to $n=7$ for $T=200$~fs. The data is normalized to the maximum value at the $4P$ resonance. 
		White dashed lines indicate $nP$ exciton energies.  The solid white line marks the diagonal and the horizontal magenta  solid line marks the band gap. 
		Off-diagonal peaks emerge that represent couplings between excitons of adjacent  principal quantum numbers $n$ (red boxes).} 
	\label{fig:2}
\end{figure}

All four pulses are collinearly polarized and originate from a single pulse generated by  a Coherent Chameleon 
Discovery laser  with a repetition rate of 80~MHz. The pulses are  
frequency-doubled in a second-harmonic generation    (SHG) unit to a center-wavelength of 571~nm. The pulse length is 700~fs (full width 
at half maximum), measured at the output of the nonlinear spectrometer, see  
\cite{som}. 
The  laser spectrum is depicted by the black line in Fig.~\ref{fig:1}(c). 
	It is shown on top of the emission spectrum, which is created by   
	vertically integrating over the rephasing 2D spectrum in Fig.~\ref{fig:2}. The laser energy is centered around 2171~meV. Spectral filtering suppresses excitation at energies above the band gap, which is nominally at $E_g$=2172.08~meV~\cite{kazimierczukGiantRydbergExcitons2014c}, and results in a slightly asymmetric spectrum with a maximum at 2166~meV. The laser pulse covers all states from $n=3$ 
	to $n=7$. 

    We study a natural Cu$_2$O sample from the Tsumeb mine in Namibia. It is polished down to 8~$\mu$m thickness to reduce reabsorption of the emitted signal within the crystal. 
    It is loosely mounted in a sample holder to avoid mounting-induced strain and cooled to 5~K in a liquid helium cryostat.

\paragraph{Two-dimensional coherent spectroscopy.---}
	Figure~\ref{fig:2}  shows  a two-dimensional rephasing amplitude spectrum of 
	excitons belonging to multiplets with $n=4$ to $n=7$  for a  delay 
	$T=200$~fs. 
The 2DCS map shows  peaks along the diagonal (white solid line) as well as off-diagonal peaks. The extracted energies of $P$ exciton states 
	are marked as white dashed lines. These are slightly redshifted  compared to literature~\cite{heckotter_energy_2025}, suggesting the presence of residual strain in the sample which we attribute to the  small thickness. 
The diagonal signals stem from absorption and 
	emission at the same energy. 
	The most prominent signal appears at the resonance energies of $4P$ whereas the amplitude of higher-lying resonances decreases continuously with $n$. 
	This is consistent with a decreasing oscillator strength toward larger $n$.

\begin{figure}[ht]
	\centering
\includegraphics[draft=false,width=\linewidth]{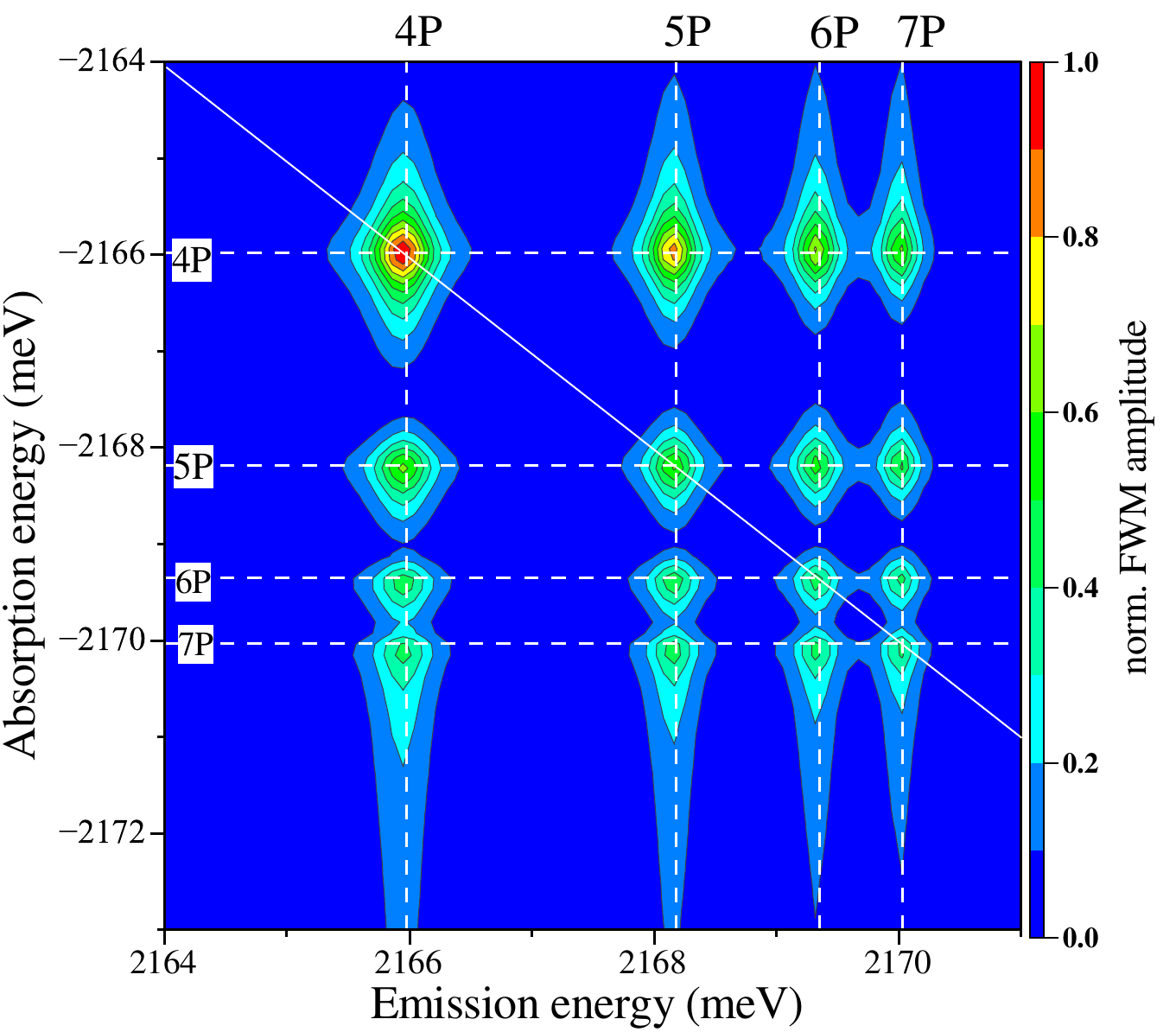}
	\caption{Amplitude of the simulated rephasing response, Eq.~\eqref{eq:Smn}, for $T = 200$~fs. 
    To approximate the effect of the laser profile, we only include the principal quantum numbers $3\le n\le 7$. 
	}
	\label{fig:3}
\end{figure}

	The most striking feature in the 2DCS maps is the appearance of  off-diagonal 
	peaks, which stem from absorption  and 
	emission at different energies and represent couplings and correlations between different exciton transitions. 
		We find couplings between adjacent states, such as $4P$ and $5P$, $5P$ and $6P$ as well as $6P$ and $7P$, that appear on both sides of the diagonal, indicating coherent coupling between the corresponding excitons, as highlighted by the red boxes. 
        Off-diagonal couplings that appear solely below the diagonal, such as the peak belonging to $4P$ and $6P$, suggest incoherent energy transfer. Notably, the off-diagonal peaks below the diagonal have about twice the amplitude of
        their counterparts above the diagonal. 
        Furthermore, vertical stripes appear below the diagonal at the exciton emission energies and absorption energies in the range between -2170~meV and -2172~meV. These absorption energies lie slightly below the nominal band gap 
        (indicated by the magenta solid line in Fig.~\ref{fig:2}).

\paragraph*{Theoretical model.---}
To model the nonlinear optical response, we use a third-order perturbative expansion in the light-matter interaction~\cite{mukamel_multidimensional_2000}. Here, for a given $P$ Rydberg exciton with principal quantum number $n$,  we assume that the oscillator strength $\mu_n^2$ obeys the scaling law $\mu_n^2 \sim (n^2-1)/n^5$, which is obtained from a hydrogenic model~\cite{elliottIntensityOpticalAbsorption1957} and agrees closely with previous absorption measurements~\cite{kazimierczukGiantRydbergExcitons2014c}. 
The exciton resonance energies $E_n$ are taken from the experiment. 
Following the framework developed in detail in Ref.~\cite{wheaton_model_2026} (see~\cite{som}), we find that the single quantum rephasing response takes the form $S^{\text{1Q}}(\omega_3,T,\omega_1) = \sum_{mn} \mu_m^2 \mu_n^2 S^{\text{1Q}}_{mn}(\omega_3,T,\omega_1)$, with 
        \begin{align}\label{eq:Smn}
        S^{\text{1Q}}_{mn}(\omega_3,T,\omega_1) &= \frac{1+e^{i T(E_m-E_n)}}{\hbar\omega_1+E_m+i\Gamma_m}\left( \frac{1}{\hbar\omega_3-E_n+i\Gamma_n}\right. \notag\\
        &\quad\left.-\frac{1}{\hbar\omega_3-E_n-\Sigma_{mn}(\hbar\omega_3+i\Gamma_n)+i\Gamma_n}\right) .
        \end{align}
Here, $\omega_1$ and $\omega_3$ are the absorption and emission frequencies, respectively, while $\Gamma_n$ is the homogeneous broadening resulting from the finite lifetime of the $n$-exciton due to radiative and nonradiative decay channels.  
Equation~\eqref{eq:Smn} clearly shows that the rephasing signal vanishes in the absence of the self energy $\Sigma_{mn}$ which captures the impact of interactions between $n$ and $m$ Rydberg excitons. 

At the exciton densities in our experiment~\cite{som}, the interaction self energy is to a good approximation given by $\Sigma_{mn}(\omega)=\frac{1}{\mathcal{V}}T_{mn}(\omega)$, where $T_{mn}(\omega)$ is the scattering $T$ matrix for an $m$- and an $n$-exciton with zero incoming and outgoing relative momentum, and $\mathcal{V}$ is the effective volume in which the two excitons interact.
Owing to their large spatial extents, interactions between Rydberg excitons are generally dominated by the van der Waals potential $V(r)=C_6/r^6$, where the coefficient $C_6(m,n)$ describing interactions between $m$- and $n$-excitons in Cu$_2$O  has been observed to obey a scaling law $C_6(m,n) \sim m^4 n^4/(m^{-3}+n^{-3})$~\cite{heckotterAsymmetricRydbergBlockade2021}. Motivated by this scaling, we use a separable Gaussian potential, where we assume that both its associated scattering length $a_{mn}$ and range $1/\Lambda_{mn}$ obey the same scaling law as the van der Waals length $r_{\text{vdW}}\sim C_6^{1/4}$, i.e.,
\begin{align}
a_{mn} &= a_0 \frac{m n}{(m^{-3}+n^{-3})^{1/4}} ,\\
\Lambda_{mn}^{-1} &= \Lambda_0^{-1}\frac{m n}{(m^{-3}+n^{-3})^{1/4}} ,
\end{align}
resulting in the scattering $T$ matrix~\cite{som}
\beq 
T_{mn}(\omega)= \frac{4\pi \hbar^2}{m_{\rm X}} \left[\frac{1}{a_{mn}} - \kappa \, \text{erfc}[\kappa/\Lambda_{mn}] \exp[\kappa^2/\Lambda_{mn}^2]  \right]^{-1} ,
\eeq
where $\kappa = \sqrt{-m_{\rm X}(\omega-E_n+i0)/\hbar}$. Here, the exciton mass is related to the bare electron mass via $m_{\rm X}\approx1.56m_0$~\cite{naka_cyclotron_2012}.

\begin{figure}[ht]
	\centering
	\includegraphics[draft=false,width=\linewidth]{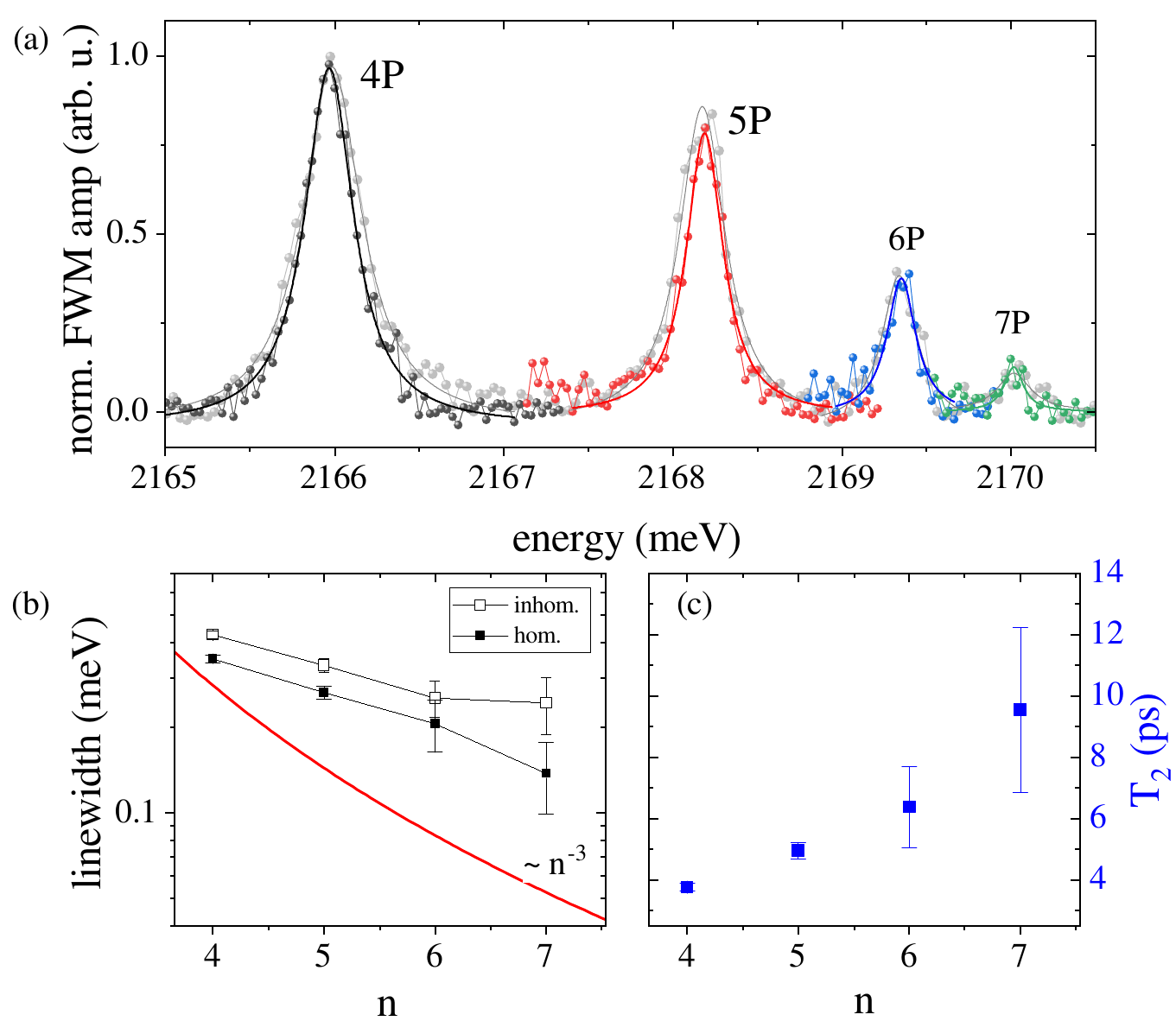}
	\caption{(a) Cut along the diagonal (gray) as well as cuts along the cross-diagonals for $n=4$ to $n=7$. Solid lines are Lorentzian fits.   (b) The homogeneous and inhomogeneous linewidths show an overall decreasing trend with $n$ that is slower than $n^{-3}$. Inhomogeneous widths are 20~\% larger than homogeneous widths. (c) Coherence times $T_2$.}
	\label{fig:4}
\end{figure}

Our model is specified by the two underlying length scales $a_0$ and $\Lambda_0^{-1}$, the homogeneous linewidths $\Gamma_n$, and the effective volume $\mathcal{V}$. 
The latter is fixed using the experimentally estimated density $1/\mathcal{V}=10^{15}\,\text{cm}^{-3}$~\cite{som}. Observing that the measured homogeneous linewidths in Fig.~\ref{fig:4} scale to a good approximation like $1/n$, we take $\Gamma_n = \Gamma_0/n$. We treat the remaining inputs as fitting parameters, obtaining $\Gamma_0=1$~meV, $a_0=1$~nm, and $\Lambda_0^{-1}=0.1$~nm. Note that this choice of parameters corresponds to an overall attraction. 

\paragraph*{Comparison between theory and experiment.---}
Figure~\ref{fig:3} shows the simulated spectrum, which is seen to closely reproduce the main spectral features of our amplitude measurements in Fig.~\ref{fig:2}. We emphasize that our theory only incorporates coherent exciton-exciton interactions and does not feature nonradiative processes like phonon-assisted relaxation. 
This strongly supports our claim that the observed off-diagonal signals appearing on both sides of the diagonal predominantly originate from coherent processes. One notable difference between experiment and theory lies in the fact that the simulated spectrum exhibits coherent coupling peaks between all exciton states, whereas several of these peaks, particularly those coupling non-adjacent excitons above the diagonal, are not visible in the experimental spectrum. Furthermore, we observe a strong asymmetry in the strength of off-diagonal peaks above and below the diagonal which is not reproduced by the model.
This discrepancy strongly suggests a contribution from inelastic scattering processes, such as collisions of two highly excited Rydberg excitons into lower-lying states with large relative momenta. Phonon-assisted relaxation may also contribute to the observed asymmetry~\cite{moody_exciton_2011, hao_coherent_2016}. Such processes are beyond the scope of our present model, which considers only elastic exciton-exciton interactions. 

    Remarkably, the simulation also reveals vertical stripes below the diagonal, which arise from the extended tails of the off-diagonal peaks. While similar features have previously been attributed to many-body interactions between excitons and continuum states in the literature~\cite{borca_optical_2005}, our simulation shows that coherent exciton-exciton interactions alone can give rise to such spectral features.  %and suggest that interactions with the electron-hole continuum play a minor role under the present experimental conditions.}
    In our model, these long vertical tails arise from the  ``dispersive'' lineshapes of the peaks---characteristic of peaks resulting from excitation-induced shifting and dephasing---which we find decay like $1/\omega_3^2$ along the emission axis but only like $1/\omega_1$ along the absorption axis.

\paragraph*{Homogeneous and inhomogeneous linewidths.---}
Beyond the observed couplings, the 2DCS spectra also allow us to distinguish homogeneous from inhomogeneous broadening by comparing the diagonal and cross-diagonal linewidths. The resonance peaks in Fig.~\ref{fig:2} are not elongated strongly along the diagonal compared to the 
		width along the cross-diagonal, indicating small inhomogeneous broadening~\cite{siemens_resonance_2010}. To quantify the broadening, we analyze cuts along the diagonal and cross-diagonal directions. 
	A cut through the diagonal is shown in Fig.~\ref{fig:4}(a) as gray dots. 
	The cross-diagonal cuts  are shown as coloured dots and exhibit linewidths $\Gamma_\text{hom}$ that appear slightly narrower than the diagonal widths $\Gamma_\text{inhom}$, revealing small inhomogeneous broadening.   
    We perform Lorentzian fits to the diagonal and cross-diagonal cuts, which provide inhomogeneous and homogeneous linewidths, as shown in Fig.~\ref{fig:4}(b). Both linewidths decrease with $n$, although slower than expected from an ideal $n^{-3}$-scaling~\cite{kazimierczukGiantRydbergExcitons2014c} (red line), suggesting additional dephasing mechanisms potentially arising from  excitation-induced broadening at the high intensities applied here. The ratio $\Gamma_\text{inhom}/\Gamma_{\text{hom}}$ stays rather constant around 1.2, except for $n=7$. We attribute the inhomogeneous broadening to residual strain in the sample as suggested by the redshifted resonance energies. However, additional intensity-dependent contributions to the homogeneous linewidths complicate the interpretation of the linewidth ratio.  
    Figure~\ref{fig:4}(c) displays the corresponding coherence times $T_2=2\hbar/\Gamma_\text{hom}$ that range from approximately 4 to 9 ps from $n=4$ to $n=7$.

\paragraph*{Summary and outlook.---}
	 In summary, we have investigated $P$-envelope Rydberg excitons in Cu$_2$O using 2DCS. The spectra show signatures of coherent  coupling between various exciton states of different 
	 principal quantum numbers ranging from $n=4$ to $n=7$ at about  200 femtoseconds after excitation. 
	 The main features of the experimental amplitude spectra are reproduced by a theoretical model that accounts for coherent exciton-exciton interactions. 
	 Discrepancies between experiment and theory are attributed to nonradiative processes, such as inelastic scattering of two excitons into lower-lying exciton states with high relative momenta as well as phonon-assisted relaxation, both of which are not included in the present model.  
     We find that coherent exciton-exciton interactions alone can give rise to vertical spectral features. 
	 Furthermore, the two-dimensional spectra provide homogeneous linewidths and reveal only small inhomogeneous broadening of about 20$\%$ despite the sample thickness of 8~$\mu$m. 
	 
	 Our results establish multidimensional coherent spectroscopy as a powerful tool for investigating coherence properties and couplings in Rydberg exciton systems that comprise a variety of exciton states. They pave the way for exploring their coherent dynamics and many-body interactions with picosecond time resolution and to separate coherent dynamics from incoherent energy transfer. Extending these investigations to higher principal quantum numbers is particularly interesting, as the interaction strength increases strongly with $n$. Future studies will employ double-quantum pulse sequences to directly access exciton-exciton interaction energies and two-exciton correlations.

\acknowledgments 
	We acknowledge financial support by the Deutsche Forschungsgemeinschaft through 
	projects 504522424 and 517518222. 
MMP and JL acknowledge support from Australian Research Council (ARC) Discovery Projects DP240100569 and DP250103746.
MMP is also supported through an ARC Future Fellowship FT200100619. NW acknowledges that this research was supported by the Commonwealth through an Australian Government Research Training Program Scholarship [DOI: \href{https://doi.org/10.82133/C42F-K220}{10.82133/C42F-K220}].

\bibliography{RydbergbibJH}

\end{document}